\documentclass[10pt,conference]{IEEEtran}
\usepackage[T1]{fontenc}
\usepackage{amsmath,amssymb}
\usepackage{graphicx}
\usepackage{booktabs,tabularx}

\usepackage{graphicx}
\usepackage[table]{xcolor}
\usepackage{listings}
\usepackage{multirow}
\usepackage{algorithm2e}
\usepackage{booktabs}
\usepackage{enumitem}
\usepackage{tabularx}

\definecolor{eviblue}{HTML}{4C72B0}   %
\definecolor{evired}{HTML}{DD8452}    %
\definecolor{evigray}{HTML}{EAEAF2}   %
\definecolor{evitext}{HTML}{333333}   %
\definecolor{evibg}{HTML}{F1F3F5}     %

\lstdefinelanguage{diff}{
  morecomment=[f][\color{red!70!black}\bfseries]{-},
  morecomment=[f][\color{green!60!black}\bfseries]{+},
  morecomment=[f][\color{gray!80!black}\textit]{@@},
}
\lstdefinelanguage{evidenceyaml}{
  morecomment=[l][\color{gray!70!black}\itshape]{\#},
  morestring=[b]",
  stringstyle=\color{blue!55!black},
  keywordstyle=\color{purple!70!black}\bfseries,
  morekeywords={summary,cve_type,hypotheses,title,explanation,
    supporting_evidence,source,detail,strategy_selection,
    invariant_id,primary_strategy,alternative_strategies},
  sensitive=true,
  literate={:}{{\color{gray!80!black}:}}{1}
           {-}{{\color{gray!80!black}-}}{1},
}
\lstdefinelanguage{prompttext}{
  morekeywords={MUST,NEVER,ONLY,NOT,ANY,BEFORE,WHERE},
  keywordstyle=\color{evired!85!black}\bfseries,
  morestring=[b]`,
  stringstyle=\color{eviblue!75!black},
  sensitive=true,
}
\usepackage{pifont}

\definecolor{OliveGreen}{rgb}{0,0.6,0} 
\newcommand{\ly}[1]{#1}

\ifCLASSINFOpdf
\else
\fi

\usepackage{amsmath}
\usepackage[hidelinks]{hyperref}
\usepackage{xurl}

\usepackage{url}

\usepackage[hidelinks]{hyperref}
\newcommand{\PaperTitle}{\textsc{EviFix}: Strategy-Constrained Evidence Reasoning for Automated Vulnerability Repair}
\newcommand{\revision}[1]{#1}
\hypersetup{
    pdftitle={\PaperTitle},
    pdfauthor={Fujie Zhou, Yang Wang, Lyuye Zhang, Hui Li, Wei Wang, Haoye Tian}
}

\IEEEoverridecommandlockouts
\begin{document}
\title{\PaperTitle}
\author{
    \IEEEauthorblockN{Fujie Zhou\textsuperscript{1,2,4},
    Yang Wang\textsuperscript{1,2,4},
    Lyuye Zhang\textsuperscript{5,*},
    Hui Li\textsuperscript{1,2,3,4,*},
    Wei Wang\textsuperscript{1,2,3,4},
    Haoye Tian\textsuperscript{6}}
    \IEEEauthorblockA{
        \textsuperscript{1}Institute of Software, Chinese Academy of Sciences\\
        \textsuperscript{2}University of Chinese Academy of Sciences, Beijing, China\\
        \textsuperscript{3}University of Chinese Academy of Sciences, Nanjing, China\\
        \textsuperscript{4}Beijing Key Laboratory of Intelligent Software Engineering,\\
        Institute of Software, Chinese Academy of Sciences, Beijing, China\\
        \textsuperscript{5}College of Cryptology and Cyber Science, Nankai University\\
        \textsuperscript{6}Department of Computer Science, Aalto University\\[3pt]
        {\small\ttfamily \{zhoufujie24,lihui2012,wangwei\}@otcaix.iscas.ac.cn}\\
        {\small\ttfamily wangyang251@mails.ucas.ac.cn, lyuye.zhang@nankai.edu.cn, haoye.tian@aalto.fi}
    }
    \thanks{\textsuperscript{*}Corresponding authors: Lyuye Zhang and Hui Li.}
}
\maketitle
\IEEEpeerreviewmaketitle
\begin{abstract}
In light of automated vulnerability repair (AVR), LLM-based approaches have emerged as a promising direction, yet they remain fundamentally limited: most existing approaches lack structured domain knowledge tailored to security repair, and rely heavily on statically pre-extracted context, limiting their ability to actively exploit repository-level information during reasoning.

We present \textsc{EviFix}, a strategy-constrained evidence reasoning framework for AVR that grounds repair decisions in source-anchored facts and a curated strategy space. Taking only a sanitizer crash log and the vulnerable source code as input, \textsc{EviFix} centers on two interlocking components: a \emph{strategy database} that encodes domain-expert knowledge as a hierarchical mapping from ten security invariants to concrete repair strategies, where each strategy carries a falsifiable applicability condition; and an \emph{evidence-exploration agent} that actively navigates the codebase over Code Property Graph, with each step directed at confirming or falsifying one such condition, to collect source-anchored facts linking error symptoms to structural root causes. The agent jointly produces a structured evidence package and a set of priority-ranked repair plans. Independent generation agents then instantiate each plan into a candidate patch and validate it through compilation and PoC re-execution.

\revision{Evaluated on real-world C/C++ vulnerabilities from the Vul4C benchmark, \textsc{EviFix} correctly repairs 82.8\% of them, 17.1 percentage points above the strongest baseline.} \revision{On a contamination-free set of 30 vulnerabilities disclosed after the LLM training cutoff, it correctly repairs 70.0\% of them, matching the strongest baseline at about a quarter of its token cost.} \revision{These results position strategy-constrained evidence reasoning as cost-efficient, targeted repair, and show that it repairs unseen vulnerabilities without relying on memorized patches.}

\end{abstract}

\section{Introduction}
\label{sec:introduction}
As software vulnerabilities continue to grow in both scale and severity, the traditional approach of relying on human experts to manually analyze and repair vulnerabilities has become unsustainable, making Automated Vulnerability Repair (AVR) a critical research direction in software security~\cite{Hu2025SoK}. Traditional AVR techniques, including search-based~\cite{le2011genprog}, constraint-based~\cite{nguyen2013semfix,shariffdeen2021concolic}, template-based~\cite{siqi2017vurle,zhang2022example}, and learning-based~\cite{fu2022vulrepair,chi2022seqtrans,chen2022neural} approaches, are generally limited by rigid requirements for prior knowledge and insufficient generalization to complex vulnerability patterns~\cite{li2025sok}. With the breakthrough advances in Large Language Models (LLMs), LLM-based AVR methods have demonstrated encouraging results~\cite{fu2023chatgpt}, progressing from zero-shot~\cite{pearce2023examining} and conversational repair~\cite{xia2024automated} to fine-tuned models~\cite{zhou2024out,zhang2024vuladvisor}, prompt engineering~\cite{nong2025appatch,kim2025san2patch}, and agent frameworks~\cite{zhang2025repair}.

However, existing LLM-based AVR methods still exhibit two fundamental limitations when confronting real-world vulnerabilities, severely constraining further improvement in repair capability.

\textbf{Implicit repair search space.} As probabilistic models, LLMs inherently default to the most common, localized defensive repair patterns while neglecting structural repair directions. Existing methods either rely on LLM internal knowledge for open-ended exploration~\cite{kim2025san2patch}, guide through historical patch similarity~\cite{nong2025appatch}, or perform pattern matching via retrieved repair pairs~\cite{zhang2025repair}. None of them enumerates candidate repair directions as explicit, comparable alternatives, so structural directions rarely surface as first-class options during reasoning; the repair search space is left implicitly dominated by the LLM's prior, and the resulting patches typically remain localized defensive writes near the crash site that fail to address the structural root cause. This motivates our first design point: distill real-world patches into a structured catalogue of security invariants paired with candidate repair strategies, so that the search space is explicitly enumerated by domain knowledge.

\textbf{Undirected evidence gathering.} Repair decisions hinge on answers to specific questions: which code precondition is violated, where the bad state originates, and whether other sites share the same flaw. Such answers must be collected from the codebase as line-verifiable facts, forming the evidence that supports the choice of repair direction. Existing methods, however, either ground reasoning on context that is statically pre-extracted before reasoning begins by predefined heuristics (e.g., \textsc{SAN2PATCH}'s~\cite{kim2025san2patch} crash-stack-local AST snippets, \textsc{APPATCH}'s~\cite{nong2025appatch} one-shot dependency-graph slice), or, when exploration is dynamic, conduct it without any concrete repair direction to steer it (e.g., \textsc{REINFIX}~\cite{zhang2025repair} merely instructs the agent to ``gather information necessary to understand the bug''). In both cases, what is collected is localized or undirected context rather than crash-anchored facts that can adjudicate among repair directions, leaving the LLM to default to shallow patches that target only local crash symptoms~\cite{zhang24Evaluating,wen2025vul}. This motivates our second design point: replace such context acquisition with an agent that actively probes the codebase, treating evidence collection as a tool-driven process steered by the repair direction currently under consideration.

These two design points are mutually constitutive rather than sequential: candidate repair strategies suggested by domain knowledge dictate which facts in the codebase are worth gathering, and the gathered facts in turn determine which strategy is supported by the code. Together they recast vulnerability repair as \emph{evidence-driven deductive reasoning}, mirroring how a security expert reasons about a vulnerability.

Based on this perspective, we propose \textsc{EviFix}, a strategy-constrained evidence reasoning framework for automated vulnerability repair. \textsc{EviFix} takes a sanitizer crash log and the corresponding source code as input, a setting readily available in practice given the broad deployment of sanitizers across modern C/C++ projects~\cite{song2019sok}. It transforms repair from open-ended generation into evidence-driven deductive reasoning through three stages. First, the \textbf{Crash Parsing and Deterministic Context Bootstrap} stage parses the sanitizer log and collects an initial context of objective code facts around the crash site via Code Property Graph (CPG) queries. Second, the \textbf{Strategy-Driven Evidence Analysis} stage forms the core reasoning engine: a hierarchical \emph{strategy database} distilled from the Big-Vul dataset~\cite{fan2020bigvul}, encoding 10 security invariants and their corresponding repair strategies as structured guidance, prescribes which facts can support which repair paths; an LLM agent actively explores the code repository through the CPG tools under this constraint, with every exploration step aimed at verifying a candidate strategy's applicability condition, and jointly produces a structured \emph{evidence package} and ranked repair plans. Finally, the \textbf{Patch Generation and Closed-Loop Validation} stage assigns each ranked plan to an information-isolated generation agent that produces a concrete patch, validated in a Docker sandbox via compilation and PoC re-execution.

We evaluate \textsc{EviFix} on 99 real-world C/C++ vulnerabilities from the Vul4C benchmark~\cite{Hu2025SoK}. \revision{\textsc{EviFix} correctly repairs 82 of them ($82.8\%$), $17.1$ percentage points above the strongest baseline, Codex ($65$ correct), at about one fifth of its token cost.} \revision{To assess repair on vulnerabilities that post-date the backbone's pre-training, we further evaluate on AVRdataset, 30 real-world C/C++ vulnerabilities disclosed after the knowledge cutoff of our default LLM, GPT-5.2~\cite{openai2026gpt52}; \textsc{EviFix} correctly repairs 21 ($70.0\%$), matching Codex at about a quarter of its token cost.}

In summary, this paper makes the following contributions:

\begin{itemize}
    \item \textbf{A strategy-constrained evidence reasoning framework.} \revision{We propose \textsc{EviFix}, in which strategy selection is coupled with evidence collection in a single reasoning pass: the agent must establish through CPG queries the facts that a strategy's applicability condition names before that strategy can be chosen, the same evidence determines which ranked plan is instantiated, and the resulting patch is accepted only after it compiles and survives PoC re-execution in a sandbox.}

    \item \textbf{A structured vulnerability repair strategy database.} \revision{\ly{We distill 10 security invariants and 15 repair strategies from real-world patches into $\mathcal{S}_0$. Each strategy names a repair action and a falsifiable condition on the source code. RQ5 expands the catalogue to 19 invariants and 30 strategies while retaining all entries. The expanded catalogue is available in the replication package.}}

    \item \textbf{A reproducible curated benchmark.} We curate \textbf{AVRdataset}, 30 real-world C/C++ vulnerabilities disclosed between September~2025 and June~2026, post-dating GPT-5.2's knowledge cutoff.\footnote{We collected and validated each vulnerability as it was disclosed, through June~2026.} Each entry is end-to-end reproducible via compilation, PoC-triggered sanitizer crashes, and upstream-patch confirmation.

    \item \textbf{Extensive evaluation.} \revision{We evaluate \textsc{EviFix} on the Vul4C benchmark~\cite{Hu2025SoK} and our curated post-cutoff AVR dataset against representative baselines, and release our implementation and the full strategy database to support reproduction} (see the \hyperref[sec:openscience]{Data Availability} section).
\end{itemize}

\section{Background and Motivation}
\label{sec:motivation}

\begin{figure}[!t]
    \centering
    \includegraphics{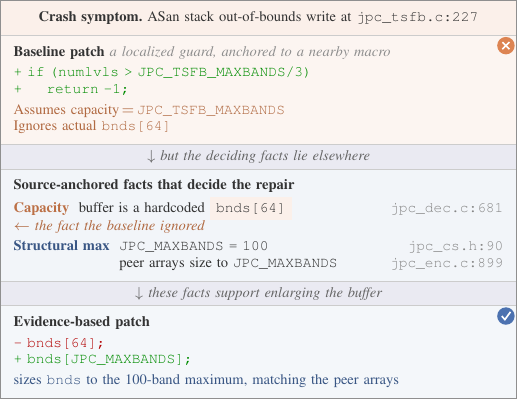}
    \caption{CVE-2016-9560: localized baseline patch versus evidence-based fix.}
    \label{fig:motivation}
\end{figure}

\subsection{Background}
Automated Vulnerability Repair (AVR) aims to shorten the often-long window during which a disclosed vulnerability remains exploitable~\cite{li2017largescale}; in C/C++ it is dominated by memory-safety bugs such as buffer overflow, use-after-free, null dereference, and integer overflow~\cite{li2025sok,Hu2025SoK}. AVR is often framed as a subset of Automated Program Repair (APR)~\cite{li2025sok}, yet the two diverge in a way that matters for patch generation: APR assumes a test suite that characterizes intended behavior, whereas AVR has only a Proof-of-Concept exploit, and a candidate patch must both eliminate that exploit and preserve the program's original functionality. Comparative studies confirm that general-purpose APR tools transfer poorly to vulnerability repair under this asymmetry~\cite{pinconschi2021comparative}. The room for failure widens once large language models are used for repair~\cite{zhou2025large}: a candidate patch may guard the wrong predicate at a locally plausible site and still leave the exploit reachable. The remainder of this section uses CVE-2016-9560~\cite{NVD_CVE-2016-9560}, a stack buffer overflow in JasPer, to make this failure mode concrete.

\subsection{Motivation}
Figure~\ref{fig:motivation} contrasts two candidate patches for this example, the symptom-site guard a state-of-the-art baseline produces and the root-cause repair, against the scattered facts that decide between them.

\noindent\textbf{The Vulnerability Context.}
The vulnerability is a stack-based buffer overflow during JPEG-2000 decoding, with AddressSanitizer reporting an out-of-bounds write at \texttt{jpc\_tsfb.c:227}. The difficulty lies not in the crash but in how the relevant facts are scattered. The crash site sits several frames deep in the wavelet-decomposition recursion, while the overflowed buffer is declared in another file, \texttt{jpc\_dec.c}, as a hardcoded \texttt{bnds[64]}; the number of elements written is instead governed by \texttt{numlvls} several functions away, so the capacity and its bound never share a scope. Worse, macros such as \texttt{JPC\_TSFB\_MAXBANDS} sit near the crash and invite a defensive guard, yet they are unrelated to the actual allocation, whose true structural maximum is defined only in the encoder modules far from the crash.

\noindent\textbf{The Limitation of Localized Patching.}
Given the crash site and error log, even the state-of-the-art LLM-based baseline \textsc{SAN2PATCH}~\cite{kim2025san2patch} produces a locally reasonable but ineffective repair (Figure~\ref{fig:motivation}): a runtime guard at the recursion entry, \texttt{if (tsfb->numlvls > JPC\_TSFB\_MAXBANDS / 3) return -1;}. It follows the default preference for a defensive check at the symptom site and implicitly assumes the buffer's capacity tracks \texttt{JPC\_TSFB\_MAXBANDS}. It does not: the allocation is the hardcoded constant \texttt{64} while \texttt{JPC\_TSFB\_MAXBANDS = 97}, so for any \texttt{numlvls} in $[22, 32]$ the check passes while \texttt{3*numlvls+1} already exceeds 64, and the overflow still fires. The patch thus defaults to a defensive check over structural alternatives and anchors it to an unverified macro rather than to the actual allocation.

\noindent\textbf{What an Adequate Repair Process Needs.}
This failure pinpoints two ingredients the localized-patching workflow lacks. First, an \emph{explicit, enumerated set of repair directions}: the structurally correct option here---enlarging the undersized array to the structural maximum---was simply absent from the model's candidate space, which had collapsed onto symptom-site guards. Second, a \emph{source-anchored basis for choosing among them}: each direction is sound only when specific facts hold (enlarging the buffer requires that its capacity be a hardcoded constant below the structural maximum), and these must be verified in the source rather than assumed from surface-similar macros. The two are coupled: the candidate set fixes which facts are decision-relevant, and the facts fix which candidate the code supports. Section~\ref{sec:approach} realizes both ingredients and revisits CVE-2016-9560 to show how their interaction yields the structurally correct patch.

\begin{figure*}[!t]
    \centering
    \includegraphics[width=\textwidth]{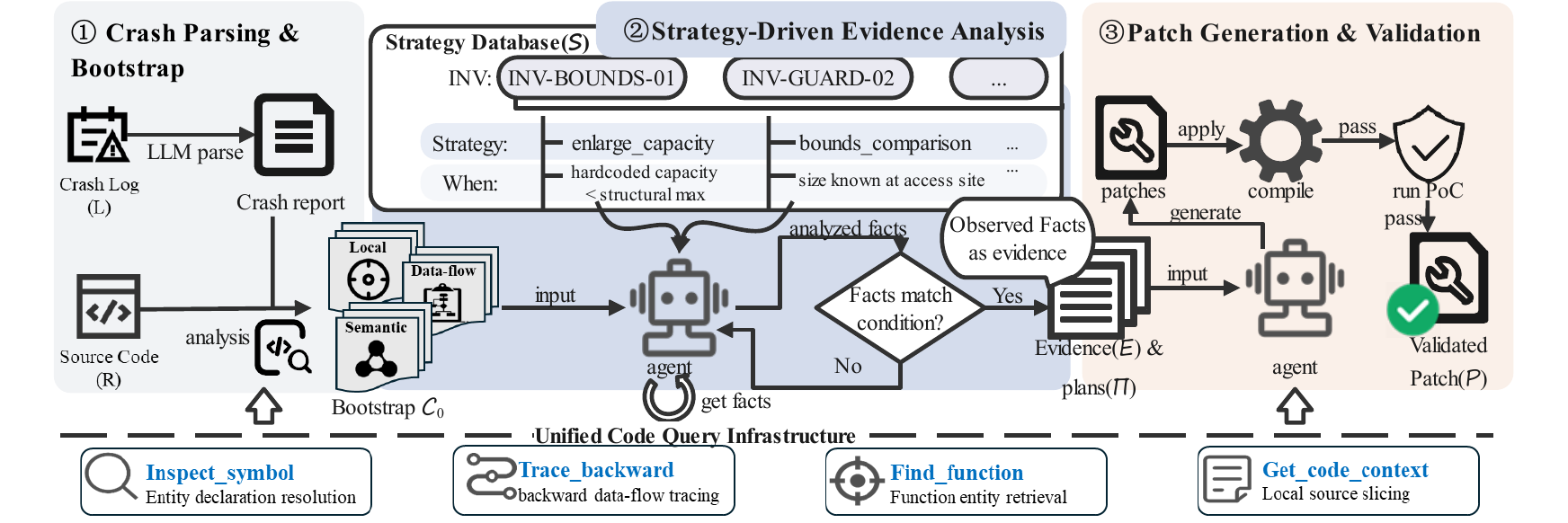}
    \caption{Overview of \textsc{EviFix}}
    \label{fig:overview}
\end{figure*}

\section{Approach}
\label{sec:approach}

This section formalizes the repair task and our strategy-constrained evidence reasoning paradigm (\S\ref{sec:formulation}), the unified CPG-based query infrastructure (\S\ref{sec:infrastructure}), and the three pipeline stages (\S\ref{sec:bootstrap}--\S\ref{sec:patch}).

\subsection{Problem Formulation and Core Paradigm}
\label{sec:formulation}

We formalize the vulnerability repair task as follows. Given a crash log $L$ produced by a runtime detector (e.g., AddressSanitizer, UBSan) and a C/C++ source repository $R$, the goal is to automatically generate a patch $P$ such that the patched program compiles successfully and the original proof-of-concept (PoC) input no longer triggers the memory or logical error. This input is deliberately minimal and readily obtainable in practice: sanitizer crash logs arise routinely from the fuzzing and continuous-integration pipelines now standard in C/C++ development~\cite{song2019sok}, so \textsc{EviFix} requires no pre-identified vulnerability location, CWE label, or accompanying test suite.

\textsc{EviFix} proposes a new paradigm of \textbf{Strategy-Constrained Evidence Reasoning}. The paradigm is organized around two core \revision{method} components:
\begin{itemize}[leftmargin=*]
\item \textbf{Evidence Package ($\mathcal{E}$):} a structured collection of causally related, objective code facts obtained through static code queries. It anchors vulnerability symptoms to deep logical root causes and refuses unverified reasoning.
\item \textbf{Strategy Database ($\mathcal{S}$):} \revision{a curated catalogue} that encodes the repair knowledge of domain experts as mappings from \emph{security invariants} to \emph{repair strategies}, converging unconstrained code generation into the instantiation of strategies under strict applicability conditions.
\end{itemize}

Under this paradigm, \textsc{EviFix} realizes $(L, R) \mapsto P$ as three pipeline stages (\S\ref{sec:bootstrap}--\S\ref{sec:patch}; overviewed in Figure~\ref{fig:overview}) that share a common action space $\mathcal{A}$, the semantic navigation primitives of \S\ref{sec:infrastructure}:
\[
(L, R)
\;\xrightarrow{\text{Stage 1}}\;
C_0
\;\xrightarrow{\text{Stage 2 } (\mathcal{S})}\;
(\mathcal{E},\, \Pi)
\;\xrightarrow{\text{Stage 3}}\;
P.
\]
The three arrows correspond to the pipeline stages: Stage~1 parses $L$ and runs deterministic queries over $R$ to bootstrap an initial context $C_0$ of source-anchored facts; Stage~2 has the LLM agent explore the codebase under the constraint of $\mathcal{S}$, jointly emitting the evidence package $\mathcal{E}$ and a priority-ranked plan list $\Pi = \langle \pi_1, \ldots, \pi_k \rangle$ ($k \le 3$), where each $\pi_i$ instantiates some $s \in \mathcal{S}$ whose applicability conditions are discharged by facts in $\mathcal{E}$; Stage~3 traverses $\Pi$ in priority order and returns the first $P_i$ whose patch passes compilation and PoC re-execution in a Docker sandbox as $P$.

\subsection{Unified Code Query Infrastructure}
\label{sec:infrastructure}

To guarantee that the facts extracted by the system are strictly objective and precise, all code retrieval in \textsc{EviFix} is built on the Joern~\cite{joern2026} CPG engine.

On top of this graph engine, we abstract four orthogonal groups of \textbf{Semantic Navigation Primitives} that together form the underlying action space ($\mathcal{A}$) shared by downstream heuristic scripts and the LLM agent:
\begin{itemize}[leftmargin=*]
\item \texttt{inspect\_symbol}: \textbf{Entity declaration resolution.} Combines the code property graph with local-scope regular-expression matching to extract structured attributes such as variable types, struct definitions, and global macros.
\item \texttt{trace\_backward}: \textbf{Backward data-flow tracing.} Based on Joern's interprocedural reaching-definition computation over the CPG, performs a backward walk to construct the causal propagation chain of a variable's state evolution.
\item \texttt{find\_function}: \textbf{Function entity retrieval.} Leveraging namespaces and AST indices, supports exact or fuzzy (regex) matching of function and procedure names across files, used to rapidly anchor specific execution units and their concrete implementations within the global codebase.
\item \texttt{get\_code\_context}: \textbf{Local physical slicing.} Extracts local source snippets within specified line boundaries, preserving original comments to provide richer natural-language semantics.
\end{itemize}

These four primitives proved sufficient to compose every higher-order query our pipeline issues. This orthogonal design converges the agent's action space without introducing redundant, overly specialized query contracts.

\subsection{Stage 1: Crash Parsing and Deterministic Context Bootstrap}
\label{sec:bootstrap}

This stage leverages the infrastructure above to transform the unstructured log $L$ into raw static-fact material carrying initial clues.

\noindent\textbf{Structured Log Parsing.}
The system first invokes an LLM to perform structured parsing of the raw sanitizer output, proactively extracting the error type (e.g., \texttt{stack-buffer-overflow}), the precise crash location, and the call-stack frames. It also cross-validates against the source to filter out non-modifiable frames (e.g., library-function callers) and compress recursive calls. These normalized outputs serve not only for localization but also establish a reference that the final validation stage uses to confirm the patch eliminates the same crash.

\noindent\textbf{Deterministic Context Bootstrap.}
Based on the parsing results, the system runs a suite of deterministic heuristic scripts that invoke the navigation primitives from \S\ref{sec:infrastructure} under fixed policies to extract the initial context $C_0$. This process requires no LLM reasoning and directly collects static source snippets for the crash site and stack frames, backward data flows for identifiers on the crash line, and related global semantics (macros and structs). $C_0$ is thus a list of possibly-relevant objective facts with no causal logic established yet, the starting point for Stage~2's autonomous exploration.

\begin{table}[!t]
\centering
\caption{Security invariants in the strategy database.}
\label{tab:strategy_library}
\renewcommand{\arraystretch}{1.15}
\setlength{\tabcolsep}{5pt}
\footnotesize
\begin{tabularx}{\columnwidth}{@{} l X @{}}
\toprule
\textbf{Invariant} & \textbf{Description} \\
\midrule
\texttt{INV-BOUNDS-01} & Memory access out of bounds \\
\addlinespace[2pt]
\texttt{INV-GUARD-02}  & Critical op without precondition check \\
\addlinespace[2pt]
\texttt{INV-ERROR-03}  & Ignored fallible-call return \\
\addlinespace[2pt]
\texttt{INV-NULL-04}   & Pointer dereferenced without NULL check \\
\addlinespace[2pt]
\texttt{INV-LOOP-05}   & Loop bound missing or incorrect \\
\addlinespace[2pt]
\texttt{INV-CONC-06}   & Unsynchronized shared state \\
\addlinespace[2pt]
\texttt{INV-ALLOC-07}  & Allocation size wrong or overflowing \\
\addlinespace[2pt]
\texttt{INV-LIFE-08}   & UAF / double-free / leak \\
\addlinespace[2pt]
\texttt{INV-DIV-09}    & Division/modulo by zero divisor \\
\addlinespace[2pt]
\texttt{INV-STRN-10}   & Unbounded string/memory copy \\
\bottomrule
\end{tabularx}
\end{table}

\subsection{Stage 2: Strategy-Driven Evidence Analysis}
\label{sec:analysis}

Evidence analysis is the core component where \textsc{EviFix} shifts the repair process from ``passive mapping'' to ``deductive reasoning.'' We construct it as the cooperative operation of two interlocking mechanisms: the strategy database (\S\ref{sec:strategy_library}) defines the search space of deduction by prescribing which objective facts can support a given repair path; strategy-constrained evidence exploration (\S\ref{sec:evidence_fusion}) then actively collects facts under this constraint, every query targeting a strategy's applicability condition, and, in the same reasoning pass, instantiates concrete repair plans.

\subsubsection{Vulnerability Repair Strategy Database}
\label{sec:strategy_library}

To constrain the search space and inject the prior knowledge of security experts, \textsc{EviFix} introduces a domain-specific vulnerability repair strategy database $\mathcal{S}$ constructed manually, via a hybrid card
sort~\cite{spencer2009card}. We use Big-Vul~\cite{fan2020bigvul} only as a comprehensive vulnerability index for locating 3{,}754 candidate CVE-linked C/C++ security patches, rather than as an authoritative source of vulnerability labels. All CVEs overlapping our Vul4C evaluation set are excluded \emph{a priori} to prevent test-set leakage. Two authors independently re-validated each candidate patch using its CVE/advisory description, commit message, unified diff, AST-level edit, and surrounding code context. Patches were retained only when the edit could be linked to a concrete security-relevant repair behavior; refactoring-only, formatting-only, feature-mixing, ambiguous, or insufficient-context patches were excluded. Each retained patch was then materialized as a card carrying its unified diff, AST-level edit operation, immediate code context, repair intent, and scope annotation.

The hybrid card sort~\cite{spencer2009card} was conducted in three passes. \emph{(i) Open sort within CWEs.} CWE labels were used only as coarse organizational hints. Within each CWE bucket, cards were grouped by the structural shape of the edit and its position relative to the vulnerable statement, yielding recurring root-cause clusters. \emph{(ii) Open sort across CWEs.} The cluster summaries from~(i) were treated as cards and re-sorted across CWE boundaries, merging clusters that exposed the same correctness obligation, such as bounds, ordering, lifetime, validation, or authorization. The ten resulting groups form the security invariants in Table~\ref{tab:strategy_library}, each reusable across multiple CWEs by construction. \emph{(iii) Strategy distillation.} Within each invariant, the distinct repair actions surfaced in the validated patches were normalized into a closed vocabulary of 15 natural-language repair strategies. Two authors performed each sorting pass independently, and disagreements were resolved through discussion. \revision{\ly{We used Big-Vul patches to build the initial catalogue, and the same steps can extend it with patches from other sources.}}

\noindent\textbf{Invariant--Strategy Two-Level Hierarchy.}
The strategy database is organized as a two-level hierarchy of ``security invariants $\to$ repair strategies.'' The upper layer is a set of semantically cohesive invariants that span across CWEs (e.g., \texttt{INV-BOUNDS-01} captures bounds safety); the lower layer is a set of concrete, intrinsically distinct repair directions. Taking \texttt{INV-BOUNDS-01} as an example, \texttt{enlarge\_capacity} (applicable when a hardcoded constant is too small) and \texttt{bounds\_comparison} (applicable for variable-length dynamic accesses) represent two essentially different repair paths. Table~\ref{tab:strategy_library} lists the ten invariants and the vulnerability pattern that characterizes each. The library contains \emph{15 unique repair strategies} in total; a single strategy may legitimately serve as a candidate under multiple invariants (e.g., \texttt{goto\_cleanup} whenever resource release must accompany an error or precondition exit), so the per-invariant candidate sets are not disjoint.

Each invariant entry consists of three elements:
\textbf{(i)~Vulnerability Pattern}, used to identify characteristic clues of the defect class from the crash log (e.g., ``write X bytes before the region'' suggests pointer underflow);
\textbf{(ii)~Core Repair Principle}, stating the correctness obligation that any patch under this invariant must preserve (e.g., ``insert a bounds check before the access and reject out-of-range values'');
\textbf{(iii)~Candidate Strategies with Applicability Conditions}, in which each strategy carries a falsifiable applicability condition (e.g., \texttt{enlarge\_capacity}: ``the fixed-size array's capacity is a hardcoded constant that is too small'').
The key value of this entry structure lies in the \textbf{applicability conditions}: each prescribes in falsifiable form ``what kind of objective facts would make this strategy hold,'' serving both as the criterion for strategy selection and as the target of subsequent exploration. This elevates the strategy database from a post-hoc lookup table into an active exploration outline, weaving strategy and evidence into the same deductive chain. \revision{\ly{For the original catalogue $\mathcal{S}_0$, each applicability condition was derived from its invariant's repair obligation after the card sort. The conditions were fixed before the original agent runs and benchmark evaluation and remained unchanged after those runs.}}

\subsubsection{Strategy-Constrained Evidence Exploration and Plan Generation}
\label{sec:evidence_fusion}

\RestyleAlgo{ruled}
\begin{algorithm}[t]
\footnotesize
\DontPrintSemicolon
\SetFuncSty{textsc}
\SetCommentSty{textit}
\SetKwInOut{Input}{Input}
\SetKwInOut{Output}{Output}
\SetKwFunction{Facts}{Seed}
\SetKwFunction{Activate}{ActivateStrategies}
\SetKwFunction{NextQuery}{NextQuery}
\SetKwFunction{Execute}{Execute}
\SetKwFunction{Update}{UpdateHypotheses}
\SetKwFunction{RankPlans}{ProposePlans}
\Input{crash context $C_0$; strategy database $\mathcal{S}$; action space $\mathcal{A}$; repository $R$}
\Output{evidence package $\mathcal{E}$; repair plan list $\Pi$}
\BlankLine
$\mathcal{E} \leftarrow$ \Facts{$C_0$}\;
$H \leftarrow$ \Activate{$C_0,\mathcal{S}$}\tcp*{active branches}
\While{$H$ has an open condition \KwSty{and} budget left}{
  $q \leftarrow$ \NextQuery{$\mathcal{E},H,\mathcal{A}$}\tcp*{probe one condition}
  $f \leftarrow$ \Execute{$q,R$}\;
  $\mathcal{E} \leftarrow \mathcal{E}\cup\{f\}$\;
  $H \leftarrow$ \Update{$H,\mathcal{E}$}\tcp*{confirm or prune}
}
$\Pi \leftarrow$ \RankPlans{$\mathcal{E},H$}\;
\Return $(\mathcal{E},\Pi)$\;
\caption{Evidence Exploration Loop}
\label{alg:evidence_fusion}
\end{algorithm}

Built on top of the initial context $C_0$, the LLM is instantiated as an agent with autonomous decision-making capability, taking over the semantic navigation primitives of \S\ref{sec:infrastructure} to proactively issue additional code queries (Algorithm~\ref{alg:evidence_fusion}). Unlike open-ended free exploration, every query by the agent aims at \textbf{confirming or falsifying the applicability condition of some strategy}, so a single \texttt{inspect\_symbol} query on a declaration can activate or invalidate several candidate branches at once. Consequently, exploration naturally converges onto a small set of active hypotheses $H$, avoiding unbounded code search.

The output of this process is a structured \textbf{Evidence Package ($\mathcal{E}$)}: the agent emits an explicit root-cause hypothesis together with supporting facts, each anchored to a concrete source location and a verbatim code snippet. A priority-ranked strategy selection is produced in the same reasoning pass: the primary strategy is justified by an already-established applicability condition, and alternative strategies are likewise derived as ranked candidates, directly feeding the multi-path patch generation in Stage~3. On the running CVE-2016-9560 example, exploration converges on the hardcoded allocation \texttt{bnds[64]}, the structural maximum \texttt{JPC\_MAXBANDS=100}, and analogous declarations using \texttt{JPC\_MAXBANDS} on the encoder side, which together satisfy the applicability condition of \texttt{enlarge\_capacity} (the fixed capacity 64 is provably below the structural maximum 100) and rank \texttt{bnds[64]}~$\to$~\texttt{bnds[JPC\_MAXBANDS]} as the top plan handed to Stage~3, while \texttt{resize\_allocation} and \texttt{bounds\_comparison} are retained as lower-ranked fallbacks. By requiring every fact to be anchored to a source location verifiable against the source code, the framework mitigates the risk of hallucinating code fragments absent from the repository.

\subsection{Stage 3: Patch Generation and Closed-Loop Validation}
\label{sec:patch}

This stage instantiates the ranked repair plans deduced in Stage~2 into source-code patches and validates them in a secure sandbox, processing the plans one at a time in priority-ranked order. The current plan is handed to a generation agent, which, taking the plan and the shared evidence package as input, materializes a patch and may issue further CPG queries to obtain any details it still needs. The patch is then validated in an isolated Docker container by reapplying the Sanitizer build and running the PoC. On a compile failure, the core error lines are fed back to the agent, which retries within a bounded number of iterations; on PoC failure, or once the retry bound is reached, the system advances to the next ranked plan and repeats the cycle. The procedure terminates as soon as a patch passes validation.

\section{Evaluation}
We first describe the experimental setup, then answer \revision{\ly{five}} research questions.

\subsection{Research Questions}
\noindent\textbf{RQ1:} \textit{How does \textsc{EviFix} compare with state-of-the-art automated vulnerability repair tools on real-world C/C++ vulnerabilities?} We compare \textsc{EviFix} against six baselines across CWE categories on Vul4C.

\noindent\textbf{RQ2:} \textit{How much does each core component, the strategy database and the evidence package, contribute, and how sensitive is the framework to the underlying LLM?} We ablate each component and substitute alternative LLMs.

\noindent\textbf{RQ3:} \textit{Among correctly repaired cases, is the strategy selection genuinely grounded in the gathered evidence, or does the system reach correct patches despite inappropriate reasoning?} We manually review all Correct cases and check whether the selected strategy matches the repair action in the final patch.

\noindent\textbf{RQ4:} \textit{Can \textsc{EviFix} generalize to vulnerabilities unlikely to appear in LLM training data?} We evaluate on vulnerabilities all disclosed strictly after the LLM training cutoff.

\noindent\revision{\ly{\textbf{RQ5:} \textit{Can we extend the strategy database to cover distinct repair obligations?} We examine provenance, invariant coverage and selection, and paired repair outcomes.}}

\subsection{Benchmarks}

\noindent\textbf{Vul4C Dataset.}
We adopt Vul4C~\cite{Hu2025SoK}, a benchmark containing 144 real-world C/C++ vulnerabilities from 23 open-source projects, each providing the vulnerable source code, a PoC exploit input, and a developer-written reference patch, \revision{and, for many projects, a developer test suite that builds and passes on the vulnerable version. Of the $99$ evaluated cases, $45$ have such a suite, $23$ have a suite that fails before patching or yields no comparable signal, and $31$ have no usable suite}.
We reproduce each vulnerability using the official Vul4C Docker environments with sanitizer instrumentation; 99 of 144 cases reproduce successfully (the rest fail due to compilation errors or non-reproducible PoC triggers in our host environment). The 99 cases span CWE-119 (25), CWE-125 (19), CWE-787 (11), CWE-369 (8), CWE-476 (7), CWE-190 (6), CWE-20 (5), and 18 from other CWEs. All systems are evaluated on this same 99-case subset.

\noindent\textbf{Newly-Disclosed Vulnerability Dataset.}\label{sec:dataset:avr}
To evaluate generalizability free of LLM training-data contamination, we construct a supplementary dataset, AVRdataset, of 30 C/C++ vulnerabilities all disclosed between September~2025 and June~2026, strictly after the GPT-5.2~\cite{openai2026gpt52} knowledge cutoff (August~31,~2025); it thus serves as a clean post-cutoff testbed for RQ4. Candidates are drawn from GitHub Security Advisories and public fix commits, then verified for authenticity and validated in a closed loop confirming the PoC triggers the sanitizer error on the vulnerable version and vanishes after the upstream patch. The dataset spans five open-source C/C++ projects (details in the open-source artifact). \revision{Twenty of the $30$ cases provide a developer suite with a clean baseline, and the same evaluation protocol applies to them.}

\subsection{Baselines}
We compare \textsc{EviFix} with six representative baselines spanning four major AVR paradigms. Since \revision{repair in our setting is driven by a sanitizer crash log and a proof-of-concept input rather than by a failing test case}, we exclude test-suite-driven APR whose repair loops need per-iteration pass/fail signals \revision{from a test that fails on the vulnerable version} (e.g., ThinkRepair~\cite{yin2024thinkrepair}, RepairAgent~\cite{bouzenia2025repairagent})\revision{; the developer suites available for many projects, as noted above, pass on the vulnerable version by construction and serve only as regression oracles}. All baselines below operate directly from the sanitizer log or a CWE/location label. As \emph{prompt-engineering} LLM methods, \textbf{APPATCH}~\cite{nong2025appatch} uses exemplar-driven adaptive prompting, and \textbf{SAN2PATCH}~\cite{kim2025san2patch} applies Tree-of-Thought reasoning over a sanitizer log, the strongest baseline matching our input. As \emph{agent-based} methods, \textbf{REINFIX}~\cite{zhang2025repair} is a ReAct~\cite{yao2022react} agent with internal/external repair-ingredient search, and \textbf{Codex}~\cite{openai-codex-cli} is OpenAI's general-purpose coding agent driven from the sanitizer log and source within its own agent loop. Finally, we include the two strongest non-LLM methods reported by Hu et al.~\cite{Hu2025SoK}: the fine-tuned \textbf{NTR}~\cite{huang2025ntr} and the symbolic, template-based \textbf{VulnFix}~\cite{zhang2022program}.

\subsection{Metrics}

We adopt the two-tier patch evaluation criterion widely used in automated vulnerability repair. Each tool produces at most one final patch per vulnerability, which we label as follows.

\noindent\textbf{Plausible.} A patch is \emph{Plausible} if, after recompiling with the same sanitizer configuration and rerunning the original PoC, the sanitizer no longer reports the target error\revision{, and, when the project provides a developer test suite that builds and passes on the vulnerable version, the patched build also passes that suite}. A Plausible patch may still overfit to the PoC, suppressing the signal for the specific input without addressing the root cause (e.g., guarding only the crash site instead of the upstream out-of-bounds computation).

\noindent\textbf{Correct.} A Plausible patch is further labeled \emph{Correct} if confirmed as semantically correct through manual review. Because a single vulnerability may admit multiple valid repairs, we do not require syntactic equivalence with the developer's reference patch: two reviewers with security expertise independently assess whether each Plausible patch addresses the same root cause without introducing new defects, with disagreements resolved by a third reviewer. The two independent judgments yield a Cohen's $\kappa$ of 0.779 (substantial agreement).

\noindent\textbf{Aggregate metrics.} We report \textbf{Pls} and \textbf{Cor} as the number of evaluated vulnerabilities whose final patch is Plausible and Correct, respectively (hence $\text{Cor} \le \text{Pls}$), together with their rates over the evaluated set to facilitate cross-dataset comparison.

\subsection{Implementation}

\textsc{EviFix} is implemented in Python~3.11, using LangGraph~\cite{langgraph2026} for the agent workflow and Joern~\cite{joern2026} for CPG construction and querying. Unless otherwise stated, all LLM-driven agents use GPT-5.2~\cite{openai2026gpt52} (knowledge cutoff August~2025) at temperature 0. All experiments default to this same GPT-5.2 backbone unless a model change is under study, with Codex run through the Codex CLI~\texttt{0.142.2}; NTR and VulnFix instead reuse the per-vulnerability results of Hu et al.~\cite{Hu2025SoK} mapped to our subset. We otherwise preserve each tool's released configuration, retargeting REINFIX's CPG queries from Java to C/C++ and supplying APPATCH the crash-site frame and CWE label as its required location and type inputs, without ever exposing developer-patch content. Across all systems, the LLM operates without network access and is restricted to exploring the project's source code.

\subsection{RQ1: Overall Effectiveness} \label{sec:eval:rq1}

We answer RQ1 along two axes: \emph{effectiveness} examines repair power across CWE categories together with the design flaws that hold each baseline back, and \emph{cost efficiency} contextualizes those gains against token consumption.

\begin{table}[!t] \centering \caption{Repair performance on the Vul4C dataset.} \label{tab:main}
\setlength{\tabcolsep}{2pt}\renewcommand{\arraystretch}{0.95}\footnotesize\begin{tabular*}{\columnwidth}{@{\extracolsep{\fill}} l rrr rr} \toprule
& \multicolumn{3}{c}{\revision{\textbf{All 99 cases}}} & \multicolumn{2}{c}{\revision{\textbf{45-case subset}$^{\dagger}$}} \\
\cmidrule(lr){2-4}\cmidrule(lr){5-6}
\textbf{Approach} & \textbf{Cor} & \textbf{Pls} & \textbf{Avg Tok.} & \textbf{Cor} & \textbf{Pls} \\
\midrule
APPATCH    & 16 (16.2\%) & 21 (21.2\%) & 13.9k & 9 (20.0\%) & 10 (22.2\%) \\
SAN2PATCH  & 39 (39.4\%) & 50 (50.5\%) & 158.3k & 16 (35.6\%) & 19 (42.2\%) \\
REINFIX    & 20 (20.2\%) & 21 (21.2\%) & 191.8k & 5 (11.1\%) & 6 (13.3\%) \\
NTR        & 8 (8.1\%)   & 10 (10.1\%) & ---$^{\ddagger}$ & 7 (15.6\%) & 9 (20.0\%) \\
VulnFix    & 11 (11.1\%) & 20 (20.2\%) & ---$^{\ddagger}$ & 4 (8.9\%) & 7 (15.6\%) \\
Codex  & 65 (65.7\%) & 78 (78.8\%) & 610.0k & 25 (55.6\%) & 33 (73.3\%) \\
\midrule
\textbf{\textsc{EviFix}} & \textbf{82 (82.8\%)} & \textbf{88 (88.9\%)} & \textbf{128.6k} & \textbf{33 (73.3\%)} & \textbf{36 (80.0\%)} \\
\bottomrule
\end{tabular*}
\par\smallskip
\noindent\begin{minipage}{\columnwidth}\small
\revision{$^{\dagger}$ Cases whose project supplies a developer test suite that builds and passes on the vulnerable version.}\\
$^{\ddagger}$ NTR and VulnFix do not consume tokens.
\end{minipage}
\end{table}

\noindent\textbf{Effectiveness.} \textsc{EviFix} correctly repairs \revision{$82/99$} vulnerabilities (\revision{$82.8\%$}), \revision{$17.1$ percentage points above} the strongest baseline (the general-purpose coding agent Codex, \revision{$65$}) and more than $2\times$ every dedicated repair tool (next-best SAN2PATCH, \revision{$39$}).
Furthermore, \revision{$82$} of \textsc{EviFix}'s \revision{$88$} plausible patches (\revision{$93.2\%$}) are also Correct, versus \revision{$65/78$} (\revision{$83.3\%$}) for Codex, \revision{$39/50$} (\revision{$78.0\%$}) for SAN2PATCH and $11/20$ ($55.0\%$) for VulnFix: patches that pass validation are almost always semantically aligned with the developer's fix, leaving little room for symptomatic patches (\S\ref{sec:eval:rq3}).
\revision{On the $45$ cases whose projects supply a developer test suite with a clean baseline (Table~\ref{tab:main}), \textsc{EviFix} attains $33/36$ Cor/Pls against $25/33$ for Codex, and the top three systems keep their order.}

\paragraph{Significance} \revision{To test how the margin is distributed across cases, we compare per-case outcomes with a paired McNemar test. \textsc{EviFix} repairs $20$ cases that Codex does not and misses $3$ that Codex repairs; against SAN2PATCH the disagreement is entirely one-directional ($43{:}0$), so every case SAN2PATCH repairs, \textsc{EviFix} also repairs. Both splits are far from chance ($p=4.9\times10^{-4}$ and $p=2.3\times10^{-13}$) and survive Holm correction.}

\paragraph{Spread across Invariants} \revision{To see whether the gain is spread across the catalogue or sits in a few invariants, we label each Vul4C case with the invariant and strategy of its developer patch (two experts, average Cohen's $\kappa=0.867$). Every populated invariant contributes correct repairs: $35/37$ on \texttt{INV-BOUNDS-01}, $16/24$ on \texttt{INV-GUARD-02}, $10/12$ on \texttt{INV-ALLOC-07}, $20/25$ across the other five, and $1/1$ on the single case outside the taxonomy, while \texttt{INV-CONC-06} and \texttt{INV-STRN-10} have no Vul4C case. The gain therefore comes from the whole catalogue, which covers nearly all Vul4C cases.}

\paragraph{Where the Baselines Fall Short} SAN2PATCH ingests the log but has no structured repair-knowledge catalogue and cannot pull interprocedural facts on demand, so it converges on local sink-side guards that miss the upstream malformed state on cross-procedural buffer errors.
REINFIX collects context with an undirected ReAct loop that lacks a security-invariant anchor, leading to patches that reference symbols inconsistently with the actual code (echoing the hallucination mode reported by SoK~\cite{Hu2025SoK}).
APPATCH operates on a fixed pre-supplied slice and matches exemplars by CWE label, discarding the sanitizer detail that could disambiguate the root cause; the failure is sharpest on integer-overflow and improper-input-validation, where no same-CWE exemplar transfers.
VulnFix infers patch invariants by snapshot fuzzing that often masks the PoC without matching the developer's fix, while NTR is limited to single-hunk template instantiation and degrades on multi-hunk or upstream-invariant repairs~\cite{Hu2025SoK}.
Codex, a general-purpose coding agent, brings strong code-editing ability but carries no security-specific repair knowledge and no sanitizer-anchored root-cause discipline, which limits the depth of its root-cause understanding.
\textsc{EviFix} addresses these gaps jointly: the strategy database supplies the invariant-anchored repair knowledge the baselines lack, while the evidence package surfaces the upstream interprocedural facts on which sink-side guards and exemplar matching silently fail.

\paragraph{Residual Failures} \label{sec:eval:rq1:failure} We attribute \textsc{EviFix}'s residual failures, surfaced by comparing its incorrect cases against the upstream developer patches, to two dimensions. The first is a \emph{precision boundary under deep cross-module propagation}: when a root-cause path simultaneously crosses submodules, function-pointer indirect calls, and heavy macro expansion, the CPG's precision limits in field sensitivity and global alias analysis stop the agent's evidence exploration from converging on the contamination source. CVE-2016-9394 is representative: parsing state propagates indirectly through macros across \texttt{libjasper/jpc} and \texttt{libjasper/base}, so evidence reaches the module entry but not the original invalid-state site, biasing the patch toward sink-side hardening. The second is an \emph{expressiveness limitation for cross-location coordinated repairs}: the applicability conditions characterize repair as local restoration of an invariant at a single anchor and do not model coordinated multi-point edits. In CVE-2017-14649 the correct patch requires coordinated early returns and resource cleanup across several decoding branches, whereas \textsc{EviFix} hardens only the causally dominant location; UAFs with decoupled free and use sites exhibit the same dispersed pattern.

\noindent\textbf{Cost Efficiency.} To contextualize \textsc{EviFix}'s effectiveness, we analyze its token consumption, reported in the \textbf{Avg Tok.} column of Table~\ref{tab:main}.
\textsc{EviFix} consumes on average $128.6\mathrm{k}$ tokens per vulnerability. The strongest baseline, Codex, reaches \revision{$65$} correct repairs but at $610\mathrm{k}$ tokens per bug, nearly $5\times$ \textsc{EviFix}'s cost for \revision{$17$} fewer correct patches; SAN2PATCH ($158.3\mathrm{k}$) and REINFIX ($191.8\mathrm{k}$) likewise spend more while repairing far less. APPATCH is the cheapest ($13.9\mathrm{k}$) but also the weakest in absolute terms ($16$ Cor). Codex, SAN2PATCH, and REINFIX all spend tokens \emph{exploring} the reasoning space (open-ended agentic search, ToT branching, and iterative ReAct ingredient search, respectively), whereas \textsc{EviFix}'s strategy database prunes the search to a small set of invariant-grounded plans up front and produces the evidence package jointly with strategy selection in a single pass.

\noindent\textbf{Answer to RQ1.} \textsc{EviFix} correctly repairs \revision{$82$} of $99$ Vul4C vulnerabilities (\revision{$82.8\%$}) at $128.6\mathrm{k}$ tokens per bug, ahead of the strongest baseline (Codex, \revision{$65$} Cor) while spending \revision{about a fifth} of its tokens, and more than doubling every dedicated repair tool.

\subsection{RQ2: Ablation Study}

We dissect \textsc{EviFix} along two orthogonal axes: we ablate the two core components, the strategy database and the evidence package, in isolation to quantify their independent contributions and synergy, then substitute the backbone with mainstream alternatives (\S\ref{sec:eval:rq2:llm}) to verify that the gains stem from the framework design rather than a specific model.

\subsubsection{Component Ablation} \label{sec:eval:rq2:ablation}

\begin{figure}[!t] \centering
\includegraphics{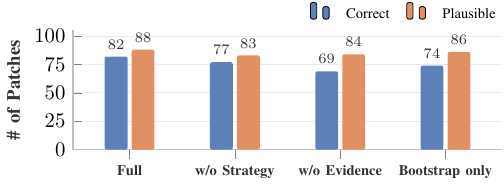}
\caption{Ablation results on Vul4C.} \label{fig:ablation} \end{figure}

To quantify the independent contribution of the two core components, we design the following ablation variants (Fig.~\ref{fig:ablation}): (1)~\textbf{w/o Strategy Database}: remove the strategy database and let the LLM freely generate repair strategies; (2)~\textbf{w/o Evidence Package}: disable the agent's active code exploration and generate repairs directly from the initial bootstrap context; \revision{(3)~\textbf{Bootstrap only}: keep the crash-parsing stage and the CPG tools while removing both components, which serves as the no-component reference point}. 

\paragraph{Contribution of the Strategy Database} Removing the strategy database reduces correct repairs from \revision{$82$} to \revision{$77$} out of 99 ($\Delta\mathrm{Cor} = \revision{5}$).
Without the invariant catalogue, the LLM reverts to open-ended exploration and converges on \emph{symptomatic} patches that are syntactically reasonable but semantically off-target, mirroring the failure mode reported for SAN2PATCH. This variant keeps the same tools and codebase access but loses the strategy-directed hypotheses, so its $\Delta\mathrm{Cor}$ isolates the value of directed, applicability-condition-driven exploration.
On CVE-2016-8887 (a NULL-pointer dereference in JasPer's JP2 \texttt{colr} destroy callback), \texttt{INV-ERROR-03} (error-path cleanup) guides the full pipeline to zero-initialize the box struct immediately after allocation, whereas the no-strategy variant chases unrelated symptoms (ICC length underflow, post-\texttt{free} nullification) that never prevent the destroy callback from touching uninitialized pointers.

\paragraph{Contribution of the Evidence Package} \revision{Removing the evidence package reduces correct repairs from $82$ to $69$ ($\Delta\mathrm{Cor} = 13$), a larger drop than that of the strategy database ($13$ vs.\ $5$).} The two components address different failure modes rather than substituting for each other: without verified facts the agent still selects a plausible strategy from the invariant catalogue, yet lacks a source-anchored point at which to instantiate it.
Crucially, this ablation does not leave the agent in an information vacuum: the bootstrap-stage crash location, call stack, and CPG context are still provided, and the agent retains the ability to invoke the semantic navigation primitives on demand during patch generation. Even so, ad-hoc exploration cannot fully substitute for the \emph{structured integration} the evidence package delivers: without it, the agent often sees \emph{where} the program crashed but not \emph{how the bad state was constructed}, and patches the sink rather than the source.
For instance, on CVE-2010-2481 (libtiff varargs type confusion) the full pipeline traces the data-flow chain back into \texttt{tif\_dirread.c} and adds tag-type validation at the \emph{origin}, whereas the no-evidence variant only inserts defensive checks around the crashing \texttt{strlen}/\texttt{memcpy} calls and fails validation because the malformed state has already been committed upstream.

\paragraph{Component Synergy} \revision{The components are complementary but not additive. Relative to the bootstrap-only variant ($74$ Cor), the evidence package alone yields $77$, the strategy database alone $69$, and the two together $82$: neither single contribution approaches the joint gain of $8$, and a strategy catalogue that the agent cannot verify is less effective than no catalogue at all.}

\subsubsection{Underlying LLM Sensitivity} \label{sec:eval:rq2:llm}

\begin{table}[!t] \centering
\caption{Backbone-LLM sensitivity on Vul4C.} \label{tab:llm}
\renewcommand{\arraystretch}{0.95}
\begin{tabular*}{\columnwidth}{@{\extracolsep{\fill}} l cc cc @{}} \toprule
\textbf{Backbone LLM} & \textbf{Correct} & \textbf{Plausible} & \textbf{$\Delta$Cor} & \textbf{$\Delta$Pls} \\
\midrule
GPT-5.2            & \textbf{82} & \textbf{88} & --     & --     \\
Claude Sonnet 4.6  & 71 & 78 & $-11$ & $-10$ \\
DeepSeek-V3.2      & 63 & 79 & $-19$ & $-9$ \\
\bottomrule
\end{tabular*}
\par\smallskip
\noindent\begin{minipage}{\columnwidth}\small
$\Delta$Cor / $\Delta$Pls: change relative to GPT-5.2.
\end{minipage}
\end{table}

As reported in Table~\ref{tab:llm}, \textsc{EviFix} achieves \revision{$82$ / $71$ / $63$} Cor and \revision{$88$ / $78$ / $79$} Pls with GPT-5.2 / Claude Sonnet 4.6 / DeepSeek-V3.2, remaining effective across three mainstream LLMs, though the degree of effectiveness varies with the underlying model's capability. Notably, Claude Sonnet 4.6 yields slightly fewer plausible patches than DeepSeek-V3.2 (\revision{$78$} vs.\ \revision{$79$}) but markedly more correct ones (\revision{$71$} vs.\ \revision{$63$}), suggesting Claude more often resolves the true root cause whereas DeepSeek-V3.2 produces symptomatic fixes that pass the sanitizer without the semantic correction a canonical repair requires.

\noindent\textbf{Answer to RQ2.}
\revision{The two components are complementary rather than additive: neither alone reproduces the gain of the full pipeline, and the strategy database in isolation is worse than the bootstrap-only baseline.} \textsc{EviFix} remains effective across three mainstream LLMs (Cor: \revision{$82$ / $71$ / $63$} for GPT-5.2 / Claude Sonnet 4.6 / DeepSeek-V3.2), reducing single-point dependence on the underlying LLM.

\subsection{RQ3: Reasoning Faithfulness} \label{sec:eval:rq3}

This section examines whether \textsc{EviFix}'s successful repairs are attributable to correct reasoning rather than selecting an incorrect strategy yet coincidentally arriving at the right patch.

For each of the \revision{$82$} Correct cases on Vul4C, two security domain experts independently annotate two labels per case, an \textbf{Acceptable Strategy Set} (strategies from the database that could logically eliminate the crash) and the \textbf{Ground-Truth Strategy} that matches the developer's patch, then reconcile disagreements into the final labels. Inter-annotator agreement is Cohen's $\kappa = 0.768$ for the Acceptable Strategy Set and $\kappa = \revision{0.746}$ for the Ground-Truth Strategy, both in the substantial-agreement range.

\paragraph{Core Metrics} We define two complementary metrics. \textbf{Acceptable Hit Rate (AHR)} is the proportion of cases in which \textsc{EviFix}'s selected strategy falls within the expert-annotated Acceptable Strategy Set, measuring whether the selection is ``logically sound''; \textbf{Ground-Truth Hit Rate (GHR)} is the proportion in which it matches the strategy actually employed in the ground-truth patch, a stricter criterion measuring alignment with the developer's intent.

\noindent Among the \revision{$82$} Correct cases, AHR is \revision{$67/82$ ($81.7\%$)} and GHR is \revision{$45/82$ ($54.9\%$)}. The high AHR shows that in most successful repairs \textsc{EviFix}'s strategy selection matches what experts independently judge a valid fix path, i.e., it is grounded in the evidence rather than coincidentally aligned with a working patch; the GHR indicates that in roughly half of these cases it also matches the developer's own choice.

The \revision{$26.8$-point} gap between AHR and GHR reflects genuine repair-path equivalence rather than reasoning errors: in essentially all AHR-only cases \textsc{EviFix} enforces the same security invariant as the developer but at a different point in the call chain (e.g., the developer adopts \texttt{bounds\_comparison} while \textsc{EviFix} selects \texttt{enlarge\_capacity}). Strategy selection thus has no single correct answer, making AHR the more appropriate faithfulness metric.

The AHR-miss cases share a common characteristic: \textsc{EviFix} favors \emph{proximal repair} (enforcing the invariant directly at the crash site, typically via \texttt{bounds\_comparison}), whereas the experts annotate a more distal fix as canonical, e.g.\ widening the arithmetic type that produced the overflowed index. \textsc{EviFix} systematically lands on the proximal end because, \revision{with only the PoC and the sanitizer available as oracle}, the evidence package anchors causality to the closest falsifiable invariant on the data path and the system has no signal to justify the broader regression footprint of an upstream fix, a cost expert developers, with full project context and a test suite, more often absorb for long-horizon robustness.

\paragraph{Ruling Out Recalled Trajectories} \revision{A plausible-looking trajectory might be reconstructed from public discussion of a known vulnerability rather than from genuine analysis.} \revision{Two observations bear on this.} First, the component ablations (\S\ref{sec:eval:rq2:ablation}) fail \emph{directionally}, whereas recall of a finished patch would degrade indifferently to which input is ablated. Second, even when repairing correctly, \textsc{EviFix} often restores the invariant through a different mechanism than the committed patch (on CVE-2016-8887 it zero-initializes the box while the developer resets the destructor pointer), a divergence memorized text would not produce.

\noindent\textbf{Answer to RQ3.} Based on the expert-annotated Acceptable Strategy Set ($\kappa = 0.768$ for the set, $\kappa = \revision{0.746}$ for the ground-truth strategy), \textsc{EviFix} achieves an AHR of \revision{$81.7\%$} and a GHR of \revision{$54.9\%$}\revision{, the remainder being cases where a different strategy restores the same invariant}. \revision{In four fifths of its correct repairs the selected strategy is one that experts independently judge able to eliminate the crash, so the patch follows from the reasoning that selected it.} \revision{Together with the two observations above and the post-cutoff results (\S\ref{sec:eval:rq4}), \textsc{EviFix}'s repair successes are consistent with evidence-grounded reasoning rather than coincidental or recall-derived trajectories.}

\subsection{RQ4: Generalizability to New Vulnerabilities} \label{sec:eval:rq4}

\begin{figure}[!t] \centering
\includegraphics{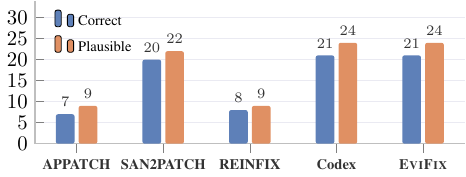}
\caption{Repair results on AVRdataset.} \label{fig:avr}
\end{figure}

Figure~\ref{fig:avr} reports the repair performance of each approach on AVRdataset. \revision{\textsc{EviFix} correctly repairs $21$ of the $30$ post-cutoff CVEs and produces plausible patches for $24$, matching Codex on both counts and one repair above the best dedicated tool (SAN2PATCH, $20$). The paired comparison has eight discordant cases, four in each direction, and does not separate the two systems ($p=1.0$), so this set supports a statement of parity. The accuracy comes at $206.1\mathrm{k}$ tokens per bug against $765.4\mathrm{k}$ for Codex ($3.7\times$).}

\noindent\textbf{Answer to RQ4.}
\revision{On AVRdataset, \textsc{EviFix} produces $21$ correct and $24$ plausible repairs with the same ten invariants and fifteen strategies, matching the strongest baseline on both counts at about a quarter of its token cost.} \revision{A catalogue distilled from pre-cutoff patches therefore transfers to vulnerabilities disclosed after the training cutoff without extension or access to their developer patches.}

\subsection{\revision{\ly{RQ5: Strategy-Database Diversity and Extensibility}}}
\label{sec:eval:rq5}

\revision{\ly{RQ1--RQ4 use the original catalogue $\mathcal{S}_0$, which contains 10 invariants and 15 strategies. To examine its extensibility, we further extracted entries using a C/C++ subset (\textbf{4,237}) of CVEfixes~\cite{bhandari2021cvefixes}. After excluding overlaps with our construction and evaluation sets, we identified independent real-world patches and curated the additional invariants and strategies following the same procedures described before. Specifically, we construct an additive catalogue $\mathcal{S}_1$ that retains every original entry and expands the database to 19 invariants and 30 strategies. The nine added invariants cover arithmetic semantics, initialization state, representation compatibility, metadata--storage consistency, recursive traversal, bitwise and shift domains, input-consumption integrity, reference identity, and cross-field structural consistency. Each new entry links its source evidence to a repair obligation, repair action, applicability condition, and boundary with existing categories. We merge duplicated repair families, screen for evaluation overlap, and freeze the catalogue before testing. The newly added entries are available in the submitted material~\cite{evifix-artifact}.}}

\revision{\ly{We also examined whether the additional invariants affect repair behavior. We evaluated $\mathcal{S}_1$ on Vul4C, where it produced 2 more Correct patches, CVE-2016-9273 and CVE-2017-9208. In CVE-2016-9273, the new metadata-consistency invariant redirected \textsc{EviFix} from an unsupported type-width hypothesis to the actual count/layout inconsistency, producing a Correct patch. This case shows that the expanded catalogue captures repair obligations missed by broader invariants. On AVRdataset, the expanded catalogue increased the Correct/Plausible results from 21/24 to 22/25 under the same repair pipeline, yielding a net gain of one Correct and one Plausible repair. This result provides further evidence that the expanded catalogue improves repair behavior across both the original benchmark and later-disclosed vulnerabilities.
}}

\noindent\revision{\ly{\textbf{Answer to RQ5.}}}
\revision{\ly{The strategy database can be systematically extended while preserving its original entries and applicability boundaries. Across the two benchmarks, $\mathcal{S}_1$ yields net Correct gains of two cases on Vul4C and one case on AVRdataset; it also increases the Plausible count on AVRdataset by one. These results show that the added invariant families are selected in practice, change repair decisions, and improve verified repair outcomes.}}

\section{Discussion}
\label{sec:discussion}

\revision{\textsc{EviFix} attains or ties for the highest correct-repair count on both benchmarks, at about a fifth to a quarter of the strongest baseline's token cost: on Vul4C the margin over that baseline is large, and on the post-cutoff set the two tie while the cost gap holds. This is the behavior the design targets, since every exploration step aims at confirming or refuting one strategy's applicability condition, so the agent reaches a repair decision with less search. We therefore characterize \textsc{EviFix} as cost-efficient, targeted repair, a reading that depends on how patches are labeled and on the contamination check, which the threats below examine.}

\subsection{Threats to Validity}

\subsubsection{Internal Validity}
LLM generation is inherently stochastic. To mitigate this, we set the decoding temperature of all LLM calls to zero for near-deterministic outputs, and report results over 99 real-world vulnerabilities, a scale at which individual run-to-run fluctuations do not alter the overall trends.
\revision{Data contamination is a central threat, as the model may have memorized known patches during training. We address it from two aspects. First, all LLM-based baselines share the GPT-5.2 backbone, so training exposure is identical across systems and \textsc{EviFix}'s advantage on Vul4C is attributable to the framework rather than to unequal memorization. Second, on the post-cutoff AVRdataset (\S\ref{sec:dataset:avr}), where no system can have seen the patches, \textsc{EviFix} repairs $21$ of the $30$ cases, tied for the highest count with Codex, at about a quarter of its token cost.}
\revision{A separate threat concerns the labels themselves: a patch that passes the PoC is not necessarily a correct repair~\cite{Hu2025SoK}. Every system is evaluated under the same protocol: PoC re-execution, the developer test suite wherever the project supplies a clean baseline, and independent review by two security experts who assess whether the patch addresses the same root cause without introducing new defects (Cohen's $\kappa=0.779$, with disagreements resolved by a third reviewer).}

\subsubsection{External Validity}
Our evaluation targets only C/C++ vulnerabilities, and results may not transfer directly to languages with different memory safety models. However, \textsc{EviFix}'s components are not inherently C/C++-specific: adapting to a new language would primarily require updating strategy database entries and configuring language-specific CPG tools (Joern already supports Java and Python), without redesigning the core framework, though cross-language applicability has not yet been validated.
Additionally, \textsc{EviFix} requires the input vulnerability to be triggerable by a sanitizer; logic flaws without sanitizer error signals are outside the current scope, and \revision{making oracles available during repair (static analyzers, fuzzing frameworks, or bug-revealing test cases)} is left to future work. The two residual failures characterized in \S\ref{sec:eval:rq1} (Residual Failures) further bound current applicability and are the focus of ongoing work.

\section{Related Work}
\label{sec:relatedwork}

We position \textsc{EviFix} relative to \revision{three threads: automated vulnerability repair (AVR), repairing by reusing patch knowledge, and agent-based program repair.}

\noindent\textbf{Automated Vulnerability Repair.} Early AVR spans search-based (GenProg \cite{le2011genprog}), constraint-based (SemFix \cite{nguyen2013semfix}, CPR \cite{shariffdeen2021concolic}), and invariant-based (ExtractFix \cite{gao2021beyond}, VulnFix \cite{zhang2022program}) methods, all limited by template coverage and strong priors such as vulnerability locations or triggering inputs \cite{li2025sok}; \revision{the constraint-based line is carried further in CrashRepair~\cite{shariffdeen2025vul}, which infers the constraints a repair must satisfy at specific program locations by sanitizer-guided concolic execution and searches code mutations that respect them.} Deep-learning approaches (VulRepair \cite{fu2022vulrepair}, SeqTrans \cite{chi2022seqtrans}, VRepair \cite{chen2022neural}) recast repair as code translation but achieve low real-world repair rates \cite{wu2023effective}. LLMs then opened new opportunities: Pearce et al. \cite{pearce2023examining} validated zero-shot repair, ChatRepair \cite{xia2024automated} introduced dialogue-based iterative refinement, and ThinkRepair \cite{yin2024thinkrepair} added Chain-of-Thought \cite{wei2022chain} reasoning. Yet these \revision{LLM-based} methods remain passive context-to-patch mappings that translate pre-extracted information without proactively exploring the codebase, and thus falter on vulnerabilities with complex logic or interprocedural dependencies.

\noindent\revision{\textbf{Repairing by Reusing Patch Knowledge.} A cross-cutting line reuses knowledge distilled from existing patches instead of reasoning from the defect at hand. VuRLE~\cite{siqi2017vurle} abstracts transformative edits and their contexts from pairs of vulnerable and repaired code into repair templates, then uses a context pattern to detect a vulnerability and select the edit pattern that repairs it. PAR~\cite{kim2013auto} extracts fix patterns from human-written patches and instantiates one when its precondition matches the code, and Prophet~\cite{Long2016prophet} learns a probabilistic model of correct code from a corpus of human-written patches to rank candidate patches. In all three, the reused knowledge fixes the shape of the edit, while applicability is decided by context matching, by a precondition over the syntax tree, or by learned likelihood.}

\noindent\textbf{Agent-based Program Repair.} Embedding LLMs within agentic frameworks lets repair systems actively explore the codebase rather than rely on statically pre-extracted context. RepairAgent \cite{bouzenia2025repairagent} introduced a fully autonomous agent for automated program repair, organizing the repair workflow as a finite state machine in which an LLM selects actions within each state. \revision{PatchAgent~\cite{yu2025patchagent} integrates fault localization, patch generation, and validation into a single agent, using a language server, a patch verifier, and interaction optimizations to reduce the cost of each repair episode, but it requires an existing test suite to validate patches and does not constrain which repair knowledge the agent applies.} REINFIX \cite{zhang2025repair} uses CPG dependency analysis for internal repair ingredients and RAG for external bug-fix pairs, reaching state-of-the-art on Defects4J, but targets general-purpose Java defects and acquires ingredients through passive similarity-based retrieval. APPATCH \cite{nong2025appatch} targets C/C++ vulnerabilities via backward slicing on System Dependency Graphs and exemplar mining, but requires known vulnerability locations and CWE types as priors. SAN2PATCH \cite{kim2025san2patch} relies on sanitizer logs with ToT-based \cite{yao2023tree} multi-path reasoning, but uses only AST-segment context, lacks interprocedural data-flow analysis, and selects strategies through open-ended LLM-internal exploration without structured domain guidance.

\revision{Whether a repair direction applies is decided by matching stored templates, by solving constraints derived from the crash path (ExtractFix~\cite{gao2021beyond}, CrashRepair~\cite{shariffdeen2025vul}), or by retrieval and model judgment; in none of these cases does an external condition state what the codebase must contain before a repair direction is chosen, nor does any of them tie a repair strategy to source-level evidence for its applicability, such as a free site paired with a later use of the same object.} In contrast, \textsc{EviFix} constructs a structured strategy database encoding domain-expert knowledge to constrain the repair search space. \textsc{EviFix} binds each exploration step to the falsifiable applicability conditions of a candidate strategy: it uses CPG-based tooling to actively explore and deepen its analysis on demand, while anchoring every collected fact to a concrete security invariant.
\section{Conclusion}
\label{sec:conclusion}

We presented \textsc{EviFix}, an automated vulnerability repair system grounded in strategy-constrained evidence reasoning, pairing a strategy database of 10 security invariants and 15 repair strategies with a CPG-based evidence agent to jointly produce a structured evidence package and ranked repair plans.
On the Vul4C benchmark, \textsc{EviFix} correctly repairs $\revision{82.8\%}$ of vulnerabilities, outperforming the strongest baseline Codex ($\revision{65.7\%}$) \revision{at about one fifth of its token cost}.
On AVRdataset (30 post-cutoff C/C++ vulnerabilities), it correctly repairs $70.0\%$ \revision{and matches the strongest baseline at about a quarter of its token cost}.
\revision{Taken together, the results position strategy-constrained evidence reasoning as cost-efficient, targeted repair, and show that it repairs vulnerabilities disclosed after the training cutoff without relying on memorized patches.}

\section*{Data Availability}
\phantomsection\label{sec:openscience}
\revision{\ly{The anonymous repository \url{https://anonymous.4open.science/r/EviFix} hosts \textsc{EviFix}, $\mathcal{S}_0$ and the $\mathcal{S}_1$ additions, Vul4C patches and labels, and links to AVRdataset build and PoC environments. }}

\section*{Acknowledgment}
This work was supported by the National Natural Science Foundation of China
(Grant No.~62472412) and the Jiangsu Provincial Science and Technology Major
Project (Grant No.~BG2025033).
This work was partly supported by the Research Council of Finland (decision number~376966).

\bibliographystyle{IEEEtran}
\bibliography{ref}
\end{document}